\documentclass{article}
\RequirePackage[a4paper]{geometry}
\pdfoutput=1 
\usepackage{mathptmx,graphicx}
\usepackage{siunitx}
\usepackage{amsmath}
\usepackage{amssymb}
\usepackage{amsthm}
\usepackage{abstract}
\usepackage{lineno}
\usepackage{siunitx}
\usepackage{lineno}

\usepackage[style=nature, url=false, doi=false, isbn=false, eprint=false, date=year]{biblatex}
\makeatletter
\newcommand*{\addFileDependency}[1]{%
  \typeout{(#1)}\@addtofilelist{#1}\IfFileExists{#1}{}{\typeout{No file #1.}}}
\makeatother

\DeclareSIUnit{\molar}{M}
\DeclareSIUnit{\wavenumber}{\per\centi\metre}

\begin{document} 
\begin{center}
{\Large\bfseries
Stimulated Raman Fieldoscopy \par}
\vspace{3ex}
{\bfseries
Kilian Scheffter$^{1,2,3}$, Soyeon Jun$^{1,2,3}$, Andreas Herbst$^{1,2,3}$, Anchit Srivastava$^{1,2}$, Hanieh Fattahi$^{1,2,*}$\par}
{\footnotesize\itshape
1. Max Planck Institute for the Science of Light, Staudtstr. 2, 91058 Erlangen, Germany\\
2. Friedrich-Alexander University Erlangen-Nürnberg, Staudtstr. 7, 91085 Erlangen, Germany\\
3. Erlangen Graduate School in Advanced Optical Technologies (SAOT), Konrad-Zuse-Straße 3-5, 91052 Erlangen, Germany\\
* Corresponding author: hanieh.fattahi@mpl.mpg.de
\par}
\vspace{3ex}
\end{center}

\begin{abstract}
Vibrational spectroscopy provides label-free access to the chemical composition of matter, yet simultaneously capturing complementary vibrational fingerprints across broad spectral ranges remains challenging. Here we introduce Stimulated Raman Fieldoscopy, a technique that simultaneously resolves the electric-field signatures of broadband stimulated Raman scattering and infrared absorption in the short-wave infrared spectral region. By combining \SI{13}{\femto\second} carrier-envelope-phase-stable Stokes pulses with \SI{1.5}{\pico\second} Raman pump pulses in the short-wave infrared, we access Raman resonances spanning \SIrange{600}{3600}{\per\centi\metre}. Pump-induced Kerr modulation further imprints infrared absorption signatures onto the detected Stokes field, extending the accessible vibrational spectrum to overtone and combination-band transitions across \SIrange{3700}{6600}{\per\centi\metre}. Temporal gating separates the coherent molecular emission from the instantaneous nonlinear background, while the spectral phase enables discrimination between Raman and infrared absorption resonances. We demonstrate the versatility of this approach across liquid and solid materials and establish its quantitative sensing capabilities through the linear concentration dependence of the $\text{C}\equiv\text{N}$ stretching resonance of acetonitrile, achieving a detection limit of $\leq \SI{30}{\milli\molar}$. By unifying complementary vibrational contrasts with direct access to the amplitude, phase, and temporal evolution of the molecular electric field, Stimulated Raman Fieldoscopy extends vibrational spectroscopy beyond conventional intensity-based observables, opening new avenues for molecular analysis with high chemical specificity.

\noindent\textbf{Keywords: Fieldoscopy, Label-free spectroscopy, Field-resolved detection, electro-optic sampling, femtosecond pulses, Stimulated Raman spectroscopy} 
  
\end{abstract}

\section*{Main}
Identifying molecular constituents in complex chemical and biological systems requires spectroscopic observables that combine chemical specificity with rich structural information. Vibrational spectroscopy addresses this challenge by probing intrinsic molecular vibrations without the need for exogenous labels \cite{Fang2009Nature, Okada2012PNAS, Movasaghi2007RamanBiologicalTissues, Wang2021NatureInterfacialWater, Valensise2019_VibrationalPhaseImaging, Jermyn2015SciTransMed, Raanan2018, cheng2021stimulated, Evans2008CARS, Zumbusch1999CARS, Freudiger2008SRS, Camp2014_BCARS}. Raman and infrared absorption spectroscopy offer complementary insights into molecular structure owing to their distinct selection rules, governed by changes in polarizability and dipole moment, respectively. Beyond fundamental vibrational transitions, overtones and combination bands in the near-infrared (NIR) and short-wave infrared (SWIR) spectral regions encode additional information on molecular composition and structure. These spectral regions are particularly attractive for probing biological and aqueous systems owing to the availability of spectral windows with reduced water absorption and lower optical scattering than at visible wavelengths \cite{Burns2007NIRHandbook, Bec2019FrontChem, TurkerKaya2017Molecules, Spearman2025HighResolutionSWIR, Thimsen2017SWIREmitters, Tu2019SWIRFluorophores, Carr2018PNAS, Chen2023ExtendedNIRII, Roblyer2025ReviewSWIR, Ceconello2025Effects}. Combining Raman and infrared contrasts therefore offers a route toward more comprehensive molecular fingerprinting, exploiting a diversity of spectroscopic signatures beyond the reach of either modality alone.

Among coherent Raman techniques, stimulated Raman scattering (SRS) has emerged as a powerful approach to label-free chemical imaging and quantitative molecular sensing owing to the linear dependence of its signal on molecular concentration. Although excitation of individual vibrational resonances provides chemically selective contrast, discriminating molecular constituents in complex environments often requires broadband spectral information. Numerous strategies have therefore been developed to extend the spectral coverage of SRS, including multichannel lock-in detection, broadband pump–probe schemes, Fourier-transform spectroscopy, dual-comb spectroscopy, time-stretch detection, and wavelength-scanning techniques \cite{Ideguchi2013Comb, Ploetz2007FSRM, Li2025PhotonCountingRaman, Rehault2015BroadbandSRS, Mohler2017DualComb, Fu2012QuantitativeSRS, guo_super-broadband_2026, Yu2024_TransientSRS, Ozeki2012_SRS, polli2018broadband, Karpf2015_TICO, Ideguchi2024UltrafastScience, Audier2020_HighSpeedSRS, Berto2017_BroadbandSRS,Liao2015_MultiplexSRS, Liao2015_SciAdv}. In conventional SRS, the detected intensity modulation arises from interference between the incident optical field and the Raman-induced field, predominantly probing the absorptive component of the third-order nonlinear susceptibility. Direct electric-field detection, in contrast, would retain both amplitude and phase information, providing access to the absorptive and dispersive components of the nonlinear response as well as its temporal evolution. These additional observables could enhance molecular specificity by facilitating the discrimination of spectrally overlapping resonances and the disentanglement of distinct light–matter interaction mechanisms.

Direct electric-field detection offers a route to accessing these additional observables while exploiting the distinct temporal signatures of resonant and nonresonant light–matter interactions. Following impulsive excitation, molecular vibrational coherences persist beyond the duration of the excitation pulse, whereas instantaneous nonresonant interactions are confined to the temporal overlap of the driving optical fields. Time-domain field measurements thus enable the separation of resonant molecular responses from the instantaneous nonlinear background while preserving their amplitude and phase. Pioneered in the terahertz and mid-infrared spectral regions \cite{Wu:96,Wu:97,Kübler_2005,Kübler_2004,Pupeza2020_FRS}, electric-field sampling at optical frequencies has historically relied on experimentally demanding attosecond streaking techniques operating under vacuum conditions \cite{hentschel2001attosecond, sommer2016attosecond, itatani2002attosecond, fattahi2016sub}. Recent advances have extended electric-field sampling to near-petahertz frequencies under ambient conditions, with continuous improvements in detection sensitivity and acquisition speed. These developments have broadened the scope of field-resolved spectroscopy, enabling investigations of ultrafast light--matter interactions across diverse material systems, including sensitive molecular and biological samples \cite{srivastava_near-petahertz_2024,herbst2022recent, keiber2016electro, alismail2020multi, zimin2021petahertz, cho2019temporal, park2018direct, korobenko2020femtosecond, sederberg2020attosecond, liu2021all, hui2022attosecond, bionta2021chip, Yeung2026, Herbst2024_LabelFreeHyperspectralMicroscopy, Jun2025_FemtosecondFieldoscopy, mamaikin2022electric, Scheffter2024_IPC_FRSRS,Scheffter2025_MulitmodalFieldResolvedSpectroscopy,Herbst_25, Wong2024FarFieldPetahertz, Zimin2023PetahertzPlasmons, Zimin2026Fieldoscopy, Gommel2025_PTF, Scheffter_2024_CompressedSensingFieldResolved}.

Here, we introduce Stimulated Raman Fieldoscopy (SRF), an approach that simultaneously probes broadband stimulated Raman scattering and infrared absorption in the short-wave infrared (SWIR) spectral region through direct electric-field detection. By combining broadband, carrier-envelope-phase-stable few-cycle Stokes pulses with spectrally narrow picosecond Raman pump pulses in the SWIR, we resolve pump-induced changes in the Stokes electric field with attosecond temporal precision. Alongside the stimulated Raman response, pump-induced Kerr modulation encodes infrared absorption signatures in the detected electric field, enabling simultaneous access to complementary vibrational contrasts. Temporal gating separates the delayed molecular response from the instantaneous nonlinear background, while its spectral phase enables discrimination between Raman and infrared absorption resonances. We demonstrate simultaneous detection of Raman resonances across 600--3600~cm$^{-1}$ and infrared absorption bands across 3700--6600~cm$^{-1}$ in liquid and solid samples, as well as quantitative molecular sensing at millimolar concentrations. By combining complementary vibrational selection rules with direct access to the amplitude and phase of the molecular response, SRF establishes a unified framework for broadband, label-free, field-resolved vibrational spectroscopy.

\begin{figure}[t]
    \centering
    \centerline{\includegraphics{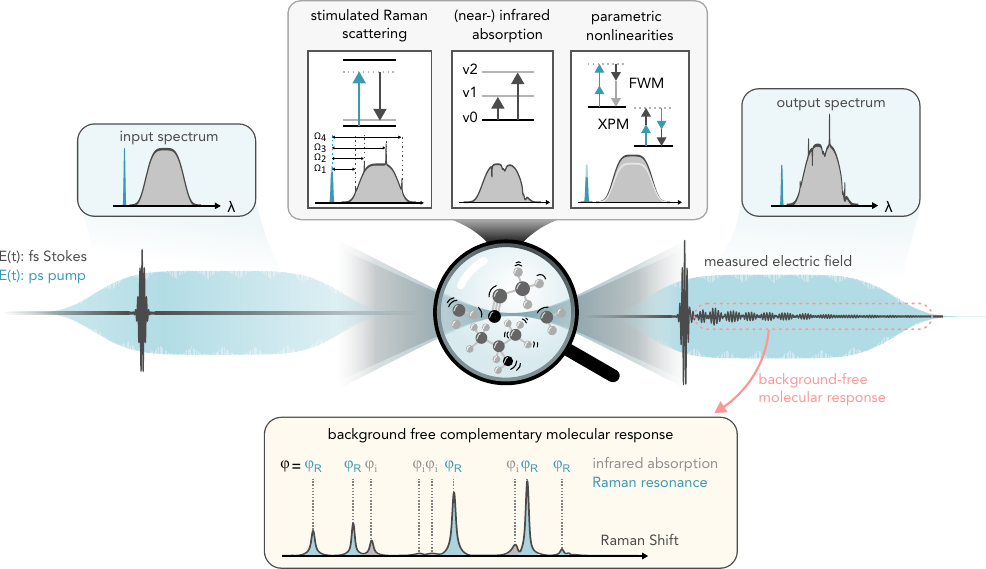}}
    \caption{\textbf{Concept of Stimulated Raman Fieldoscopy.} A broadband femtosecond Stokes pulse and a narrowband picosecond Raman pump pulse are spatially and temporally overlapped in the sample. Stimulated Raman scattering, infrared absorption, and nonresonant nonlinear optical interactions imprint their signatures onto the transmitted Stokes electric field, which is directly resolved in the time domain. Temporal gating separates the delayed coherent molecular emission from the instantaneous nonlinear background, providing simultaneous access to complementary Raman and infrared vibrational fingerprints in spectral amplitude and phase.}
    \label{Fig.1}
\end{figure}

The concept of Stimulated Raman Fieldoscopy is illustrated in Fig.~\ref{Fig.1}. A broadband, ultrashort Stokes pulse and a spectrally narrow, picosecond Raman pump pulse are spatially and temporally overlapped and focused into the sample. Through their nonlinear interaction with the sample, the pump and Stokes fields impulsively excite coherent vibrations of Raman-active molecular modes whose frequencies match the optical difference frequencies, $\nu_\text{vib} = \nu_P - \nu_S$ \cite{Yan1985}. The broad spectral bandwidth of the Stokes pulse enables the simultaneous excitation of multiple vibrational modes. Following impulsive excitation, the picosecond Raman pump continues to interact with the evolving vibrational coherences, inducing a nonlinear polarization that radiates a secondary electric field into the Stokes mode. This field maintains a well-defined phase relationship with the driving Stokes field, giving rise to stimulated Raman gain and corresponding pump depletion \cite{Kukura2007_FSRS}. Owing to the femtosecond duration of the Stokes pulse, the coherent molecular emission extends beyond the excitation pulse, enabling its temporal isolation from the instantaneous nonlinear background. In parallel with the Raman excitation pathway, the broadband Stokes pulse directly excites infrared-active vibrational transitions within its spectral bandwidth. The resulting vibrational polarization radiates a secondary electric field at the corresponding resonance frequencies, persisting beyond the excitation pulse as a coherent free-induction decay. Alongside these resonant molecular responses, nonresonant nonlinear optical interactions can modify the transmitted electric field. While each pulse can independently induce nonlinear responses within the sample, their spatial and temporal overlap enables mutual nonlinear interactions, including cross-phase modulation and four-wave mixing, leading to spectral phase modulation and the redistribution of spectral energy.

\begin{figure}[t]
    \centering
    \centerline{\includegraphics{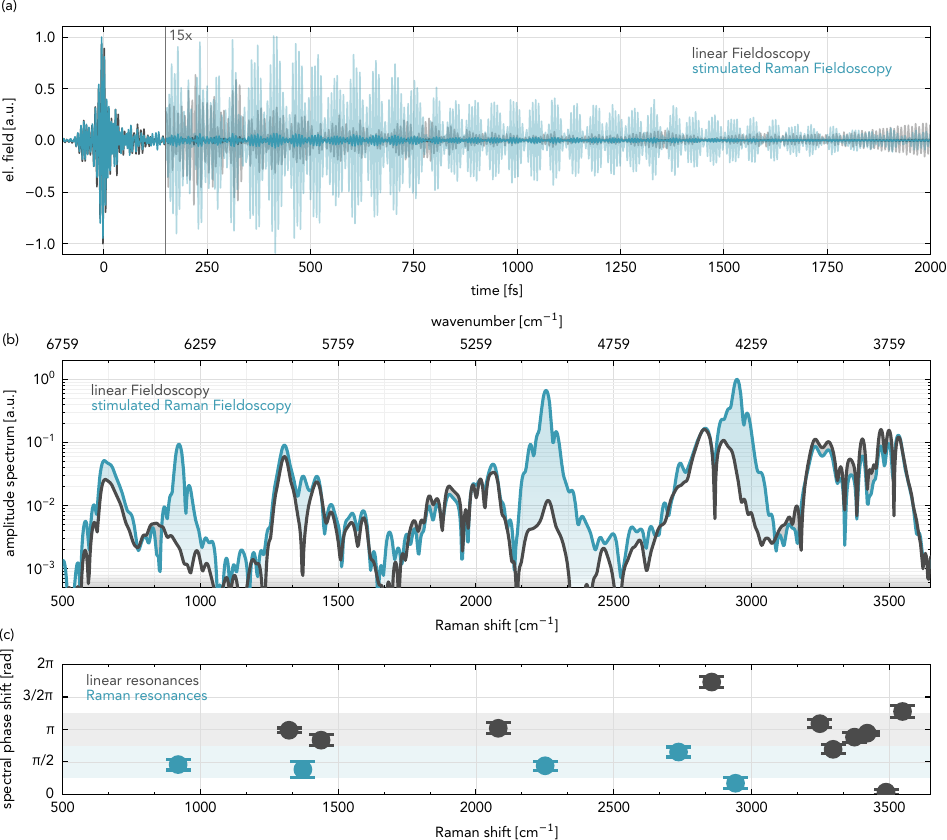}}
    \caption{\textbf{Simultaneous field-resolved detection of Raman and infrared vibrational resonances.} (a) Time-domain electric fields measured in liquid acetonitrile using Stimulated Raman Fieldoscopy (blue) and linear Fieldoscopy (black). (b) Corresponding amplitude spectra of the temporally gated molecular responses. The upper and lower horizontal axes indicate the optical wavenumber and Raman shift, respectively. (c) Spectral phase, relative to the main pulse, of selected vibrational resonances in the Stimulated Raman Fieldoscopy trace, demonstrating the characteristic phase distinction between Raman and infrared absorption resonances.}
    \label{Fig.2}
\end{figure}

By directly resolving the electric field in the time domain, Stimulated Raman Fieldoscopy captures both the instantaneous nonlinear optical response and the coherent molecular emission that persists beyond the Stokes excitation. Temporal gating separates the delayed molecular response from the instantaneous nonlinear background while retaining access to its spectral amplitude and phase. The broadband nature of the Stokes pulse, combined with phase-sensitive detection, enables simultaneous access to and discrimination between Raman- and infrared-active vibrational resonances, providing complementary molecular fingerprints within a single field-resolved measurement.

\section*{Results}

\begin{figure}[t]
    \centering
    \centerline{\includegraphics{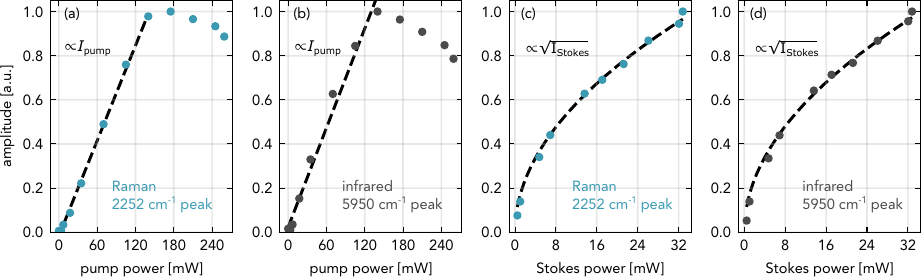}}
    \caption{\textbf{Excitation-power dependence of the field-resolved Raman and infrared responses.} (a,b) Peak spectral amplitudes of the Raman resonance at \SI{2252}{\per\centi\metre} and the infrared absorption resonance at \SI{5950}{\per\centi\metre}, respectively, as a function of Raman pump power.
(c,d) Corresponding peak spectral amplitudes as a function of Stokes power.
The dashed curves indicate linear scaling with Raman pump power and square-root scaling with Stokes power.}
    \label{Fig.5}
\end{figure}

We employ carrier-envelope-phase-stable Stokes pulses with a duration of $\SI{13}{fs}$ and a spectral bandwidth spanning \qtyrange{1.5}{2.7}{\micro\metre} ($111-\SI{200}{THz}$), together with spectrally narrow Raman pump pulses of $\SI{1.5}{ps}$ duration centered at $\SI{1375}{nm}$ to excite stimulated Raman scattering in a sample. The Raman pump is amplitude-modulated at $\SI{500}{kHz}$, and the transmitted Stokes electric field is resolved via electro-optic sampling combined with lock-in detection at the pump modulation frequency (see methods for details). This detection scheme selectively retrieves pump-induced modifications of the Stokes electric field within the sample, thereby enhancing detection sensitivity. For comparison, we perform linear Fieldoscopy, in which the transmitted Stokes electric field is directly measured in the absence of the Raman pump \cite{srivastava_near-petahertz_2024}. To demonstrate the concept, we investigate liquid acetonitrile flowing through a $\SI{400}{\micro\metre}$-thick capillary. Both Stimulated Raman Fieldoscopy and linear Fieldoscopy measurements are performed on the same sample, enabling a direct comparison of the molecular responses obtained with the two detection schemes.

Fig.~\ref{Fig.2}a shows the electric-field waveforms measured by Stimulated Raman Fieldoscopy (blue) and linear Fieldoscopy (black). Both waveforms exhibit a temporally confined main pulse followed by a long-lived, decaying electric field. To enable a direct comparison, the waveforms are temporally aligned by cross-correlating their main pulses. While the electric-field oscillations largely coincide within the main pulse, the waveforms differ considerably in the subsequent molecular response. In particular, the Stimulated Raman Fieldoscopy trace exhibits higher field amplitudes and pronounced beating dynamics persisting up to $\SI{2}{ps}$. Fig.~\ref{Fig.2}b shows the amplitude spectra obtained by Fourier transforming the temporally gated molecular response between \SI{100}{\femto\second} and \SI{2}{\pico\second}. The resulting spectra are plotted as a function of the wavenumber $\tilde{\nu}$ (top axis), and the respective converted Raman shift $\Omega_{\mathrm{Raman}} = \tilde{\nu}_\text{pump} - \tilde{\nu}_\text{Stokes}$ (bottom axis). Stimulated Raman Fieldoscopy reproduces the background-free resonances observed in linear Fieldoscopy while revealing additional distinct peaks. The spectral features common to both traces can be attributed to linear infrared absorption by combination bands of acetonitrile, residual atmospheric water vapor, and fused silica, as well as to ringing induced by spectral filtering (see SI section \ref{bands}). In addition to the shared resonances, the SRF spectrum shows further distinct peaks at a Raman shift of \SI{919}{\wavenumber}, \SI{1374}{\wavenumber}, \SI{2252}{\wavenumber}, \SI{2732}{\wavenumber} and \SI{2942}{\wavenumber} corresponding to the Raman resonances of acetonitrile.

Fig.~\ref{Fig.2}c shows the spectral phase of the molecular response relative to that of the main pulse, evaluated at the prominent resonance peaks in the SRF spectrum. Data points and error bars indicate the mean and standard deviation over seven independent measurement days. The phases of the Raman-active resonances cluster around $\pi/2$, whereas those of the infrared absorption resonances cluster around $\pi$. Deviations from these characteristic phases may arise from spectral overlap, contributions from neighboring resonances, and distortions introduced by temporal gating. Since the lock-in detection scheme selectively isolates pump-induced field variations, the presence of the transmitted Stokes pulse and its infrared absorption features implies a broadband, pump-induced modulation that maps the linear Stokes field onto the detected nonlinear field. We attribute this contribution to cross-phase modulation (XPM), whereby the pump modifies the refractive index experienced by the transmitted Stokes field, generating a nonlinear field contribution in phase quadrature with the linear Stokes field (see SI section \ref{theory_SRF}). By contrast, the delayed Raman response radiates in phase with the driving Stokes field and thus exhibits a relative phase shift of $\pi/2$ with respect to the XPM-induced main pulse. The infrared absorption features, however, undergo the same XPM-induced phase shift as the main pulse, thereby retaining the characteristic relative phase shift of $\pi$ associated with the absorptive free induction decay.

Further, we investigate the excitation-power dependence of the stimulated Raman and the linear infrared responses (Fig.~\ref{Fig.5}). From the temporally gated molecular response, we extract the peak spectral amplitudes of the Raman resonance at $\Omega_{\mathrm{Raman}} = \SI{2252}{\per\centi\metre}$ and the infrared absorption resonance at $\tilde{\nu} = \SI{5950}{\per\centi\metre}$. Both amplitudes increase linearly with Raman pump power up to \SI{140}{\milli\watt} before saturation sets in (Figs.~\ref{Fig.5}a,b). We attribute this saturation to phase distortions and deterioration of the spatial beam quality of the pump at elevated powers. In contrast to their linear dependence on the Raman pump power, both amplitudes scale with the square root of the Stokes power (Figs.~\ref{Fig.5}c,d). For the Raman resonance, the observed scaling is consistent with the direct detection of the stimulated Raman electric field, \(E_\text{Raman}\propto I_\text{pump}\sqrt{I_\text{S}}\), in contrast to conventional SRS, in which the detected intensity change scales as \(\Delta I\propto I_\text{pump}I_\text{Stokes}\) \cite{cheng2021stimulated}. For the infrared resonance, the square-root dependence on Stokes power indicates that the detected signal is linear in the transmitted Stokes field, while the linear dependence on pump power is consistent with XPM in the undepleted-pump regime. Together with the observed \(\pi/2\) phase relation, these scaling behaviours support the identification of XPM as the dominant mechanism responsible for mapping the transmitted Stokes field, including its infrared absorption features, onto the detected pump-induced nonlinear field (see SI section \ref{theory_SRF}).
\begin{figure}[t!]
    \centering
    \centerline{\includegraphics{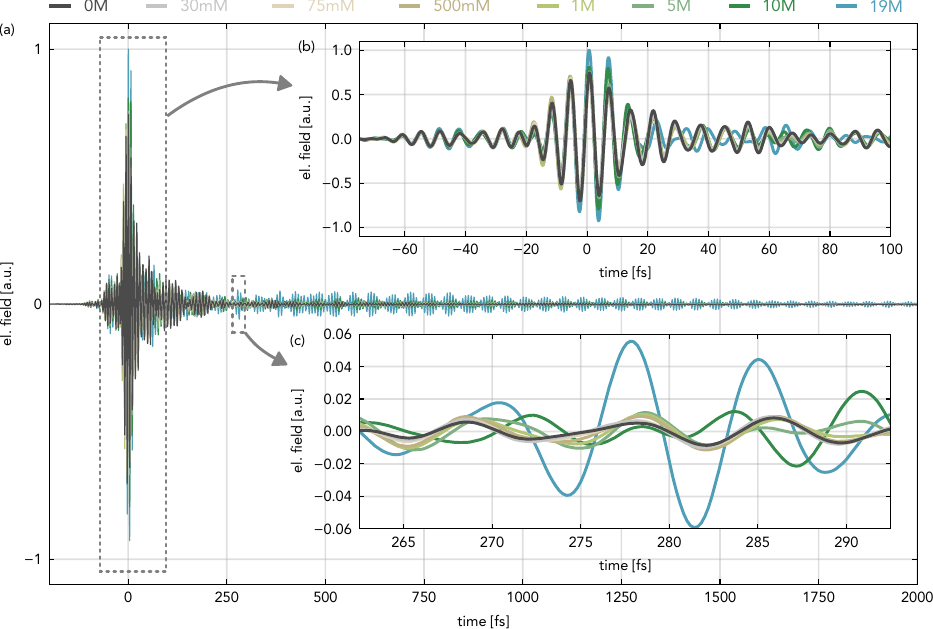}}
    \caption{\textbf{Concentration-dependent evolution of molecular electric-field waveforms.} (a) Electric-field waveforms measured by Stimulated Raman Fieldoscopy in acetonitrile--isopropanol mixtures at acetonitrile concentrations ranging from \SI{0}{M} (pure isopropanol) to \SI{19}{M} (pure acetonitrile). (b) Magnified view of the main pulse. (c) Magnified section of the delayed molecular response, illustrating the concentration-dependent evolution of the electric-field oscillations.}
    \label{Fig.3}
\end{figure}
\begin{figure}[t!]
    \centering
    \centerline{\includegraphics{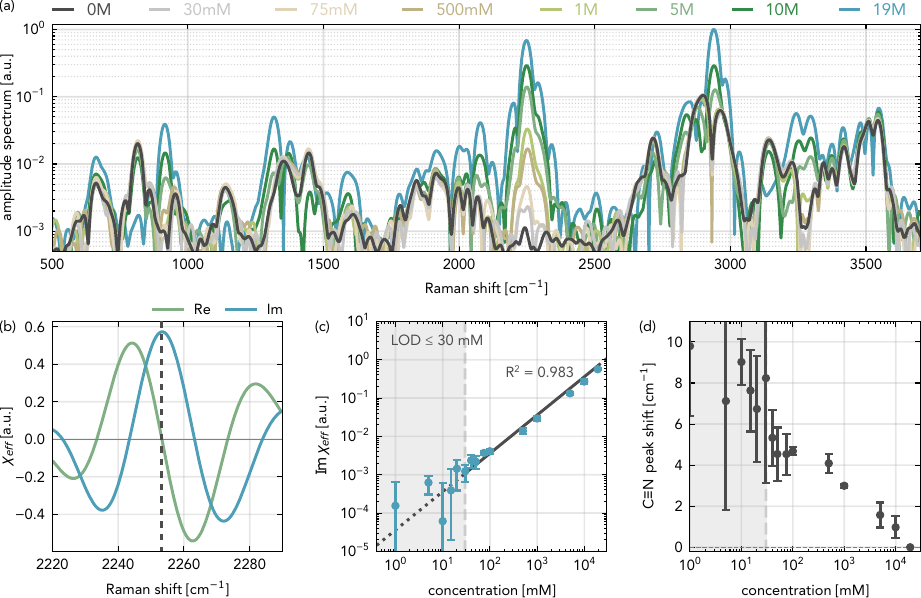}}
    \caption{\textbf{Quantitative molecular sensing through complex susceptibility retrieval.} (a) Amplitude spectra of the temporally gated molecular responses for different acetonitrile concentrations in isopropanol. (b) Real and imaginary components of the effective susceptibility $\chi_\text{eff}$ in the vicinity of the $\text{C}\equiv\text{N}$ stretching Raman resonance of pure acetonitrile at \SI{2252}{\wavenumber}. (c) Baseline-subtracted peak amplitude of the imaginary component of $\chi_\text{eff}$ as a function of acetonitrile concentration, demonstrating linear concentration dependence and a limit of detection of $\mathrm{LOD} \leq \SI{30}{mM}$.
(d) Concentration-dependent spectral shift of the $\text{C}\equiv\text{N}$ stretching resonance extracted from complex Lorentzian fits to $\chi_\text{eff}$.}
    \label{Fig.4}
\end{figure}

To investigate the concentration dependence and detection sensitivity of Stimulated Raman Fieldoscopy, we measure acetonitrile--isopropanol mixtures at varying acetonitrile concentrations. Fig.~\ref{Fig.3}a shows the measured electric fields for concentrations ranging from \SI{19}{M} (pure acetonitrile) to \SI{0}{M} (pure isopropanol). Fig.~\ref{Fig.3}b presents an expanded view of the main pulse, while Fig.~\ref{Fig.3}c highlights a selected region of the molecular response, revealing the gradual, concentration-dependent evolution of the electric field waveforms (see SI Fig. S1).

The amplitude spectra of the temporally gated molecular responses extracted from the field measurements in Fig.~\ref{Fig.3} are shown in Fig.~\ref{Fig.4}a. The spectra reveal multiple background-free resonances whose presence and relative amplitudes depend on the acetonitrile concentration, with pure acetonitrile and pure isopropanol exhibiting distinct spectral fingerprints. Most notably, the $\text{C}\equiv\text{N}$ stretching Raman resonance of acetonitrile at \SI{2252}{\per\centi\metre} lies in a spectral region free of isopropanol resonances. Its amplitude decreases with decreasing acetonitrile concentration over three orders of magnitude before reaching the noise floor.

Access to the full complex electric field further enables the retrieval of an effective susceptibility $\chi_\text{eff}(\omega)$ across the measured spectral bandwidth. For this purpose, the field of the main pulse $E_\text{main}$ and the molecular response $E_\text{mol}$ are separately isolated by temporal gating, and subsequently Fourier transformed. The ratio of the resulting complex spectra, $\chi_\text{eff}(\omega) = \tilde{E}_\text{mol}(\omega)/\tilde{E}_\text{main}(\omega)$, yields the complex molecular transfer function, whose real and imaginary parts encode the dispersive and absorptive components of the molecular response, respectively (see SI section \ref{theory_SRF}). The simultaneous acquisition of both field contributions makes this retrieval inherently robust against day-to-day variations in the spectral intensity and phase of the driving pulse. Fig.~\ref{Fig.4}b shows the real and imaginary components of $\chi_\text{eff}$ at the highest acetonitrile concentration at the $\text{C}\equiv\text{N}$ stretching resonance, showing the dispersive and absorptive line shapes of a Raman susceptibility. The imaginary component exhibits a symmetric absorptive peak, whereas the real component displays the characteristic antisymmetric dispersive line shape with a zero crossing at the resonance frequency. The oscillatory features in the spectral wings are artifacts introduced by temporal gating. 

In Fig.~\ref{Fig.4}c, we quantify the concentration dependence of the $\text{C}\equiv\text{N}$ stretching resonance using the peak amplitude of the imaginary part of $\chi_\text{eff}$ obtained across four independent measurement days. The baseline-subtracted amplitudes span four orders of magnitude, with the relative standard deviation increasing toward lower concentrations. Adopting a detection criterion that requires the mean signal amplitude to be at least twice its standard deviation, we identify \SI{30}{mM} as the lowest measured concentration satisfying this criterion, yielding an upper bound on the limit of detection (LOD) of $\mathrm{LOD} \leq \SI{30}{mM}$. A linear fit to the data above the LOD yields a coefficient of determination of $R^2 = 0.983$, demonstrating a high degree of linearity in the concentration dependence of the molecular response. To assess the system's ability to reproducibly resolve subtle spectral shifts, we extract the $\text{C}\equiv\text{N}$ resonance position at each concentration by fitting the measured complex susceptibility $\chi_\text{eff}$ with a complex Lorentzian. Simultaneously accounting for the dispersive and absorptive components enables precise determination of the resonance position, revealing a systematic shift toward higher wavenumbers with decreasing acetonitrile concentration, as shown in Fig.~\ref{Fig.4}d. This trend is consistent with concentration-dependent changes in intermolecular hydrogen bonding between acetonitrile and isopropanol, which modify the local vibrational environment of the $\text{C}\equiv\text{N}$ bond~\cite{Tukhvatullin_2007}.

\begin{figure}[t]
    \centering
    \centerline{\includegraphics{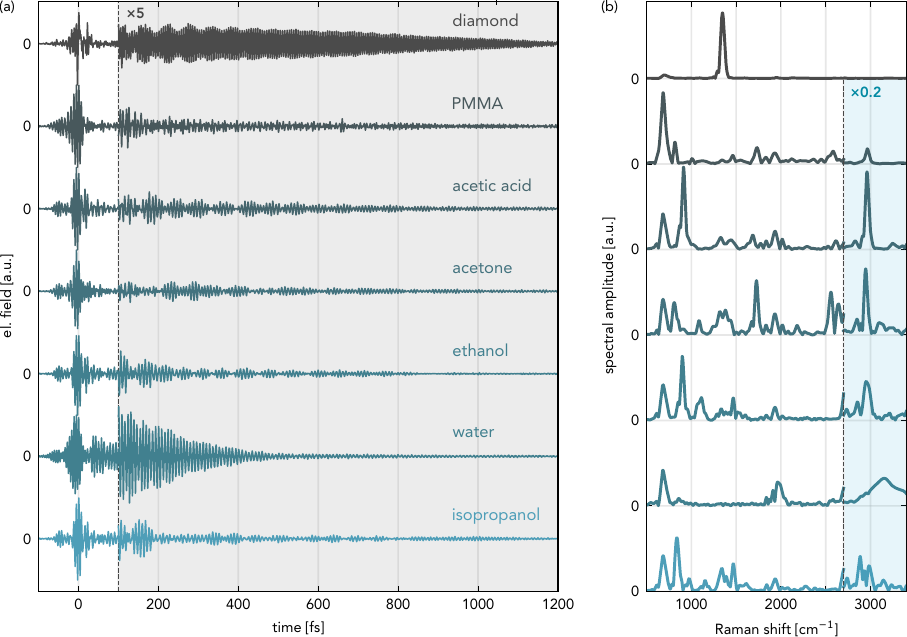}}
    \caption{\textbf{Stimulated Raman Fieldoscopy of various liquid and solid samples.} (a) Detected electric field in the time domain. (b) Corresponding spectral amplitudes of the temporally gated molecular response.}
    \label{Fig.6}
\end{figure}

To demonstrate the broad applicability of Stimulated Raman Fieldoscopy, we investigate a diverse range of liquid and solid samples, including common solvents (acetic acid, acetone, ethanol, water, and isopropanol) and solid materials (diamond and PMMA). Fig.~\ref{Fig.6}a shows the measured electric fields in the time domain, capturing the characteristic vibrational free-induction decay dynamics of the individual samples, while Fig.~\ref{Fig.6}b presents the corresponding amplitude spectra of the temporally gated responses. The distinct vibrational fingerprints resolved across these chemically and physically diverse materials highlight the versatility of the technique. Of particular relevance to biological applications is the near absence of pronounced Raman resonances in water within the investigated spectral range, providing a low-background environment for future high-sensitivity measurements of biological specimens.

\section*{Discussion}

Label-free vibrational spectroscopy enables non-destructive chemical analysis by probing intrinsic molecular vibrations. Discriminating molecular species with high specificity, however, requires broadband access to their characteristic vibrational fingerprints. Stimulated Raman Fieldoscopy addresses this challenge by directly resolving the electric field in the time domain, enabling background-free detection of both stimulated Raman and infrared absorption resonances in spectral amplitude and phase. The accessible Raman spectral range extends from \SI{600}{\wavenumber} to \SI{3600}{\wavenumber}, encompassing the resonance-rich molecular fingerprint region and higher-frequency vibrations, including C--H stretching modes. Concurrently, the infrared absorption response spans \SIrange{3700}{6600}{\wavenumber}, providing access to overtone and combination-band transitions. By unifying these complementary spectroscopic modalities within a single broadband, field-resolved measurement, Stimulated Raman Fieldoscopy exploits their distinct vibrational selection rules to increase the molecular information content and enhance chemical specificity.

Direct detection of the stimulated Raman electric field preserves the linear dependence on molecular concentration and Raman pump intensity while exhibiting a square-root dependence on Stokes intensity, $E_{\mathrm{Raman}} \propto \chi^{(3)} I_{\mathrm{pump}} \sqrt{I_{\mathrm{Stokes}}}$, as experimentally demonstrated in this work. In contrast to conventional intensity-based SRS detection, for which $\Delta I \propto \mathrm{Im}\{\chi^{(3)}\} I_{\mathrm{pump}} I_{\mathrm{Stokes}}$, field-resolved detection offers reduced sensitivity to relative Stokes intensity fluctuations while providing direct access to the complex molecular susceptibility. Beyond these favorable scaling properties, access to both spectral amplitude and phase opens new opportunities for molecular analysis. Conventional spectral decomposition based solely on intensity measurements can yield ambiguous solutions, particularly in the presence of closely spaced or overlapping resonances. Simultaneous fitting of the intrinsically linked absorptive and dispersive line shapes provides additional constraints that could reduce parameter degeneracies and improve the reliability of spectral decomposition. Furthermore, the characteristic zero crossing of the dispersive profile complements the absorptive peak, potentially enabling more precise determination of vibrational resonance frequencies. Access to the complex electric field further enables phase-based discrimination between Raman and infrared absorption resonances. As demonstrated in this work, Raman resonances exhibit a spectral phase of approximately $\pi/2$ relative to the main pulse, whereas infrared absorption resonances exhibit a phase of approximately $\pi$. This characteristic phase distinction provides an intrinsic spectroscopic contrast for identifying the underlying light--matter interaction mechanisms within a single broadband measurement.

Beyond its spectroscopic capabilities, Stimulated Raman Fieldoscopy offers opportunities for investigating ultrafast molecular dynamics. Time--frequency analysis of the measured electric field enables tracking of individual vibrational resonances through their temporal evolution in amplitude, linewidth, frequency, and phase (see SI Fig. S2). These observables could provide insights into vibrational dephasing, transient molecular configurations, and the formation and relaxation of reaction intermediates on sub-cycle timescales. Moreover, the combination of temporal and complex spectral information from complementary Raman and infrared responses provides information-rich datasets particularly suited to data-driven analysis and machine-learning approaches for identifying and quantifying molecular constituents in complex mixtures \cite{Kepesidis2026Discretization, CocaLopez2025RamanAI}.

Furthermore, the weak spectral response of water across much of the investigated spectral range provides a favorable spectral window for probing biological specimens in their native aqueous environments \cite{Scheffter2026_CLEO_Neurotransmitters}. Recent advances in super-resolution label-free Fieldoscopy~\cite{Jun_SPIE_2026,Jun2025_FemtosecondFieldoscopy,jun2024nonlinear} offer a promising route toward integrating the complementary molecular specificity of Stimulated Raman Fieldoscopy with nanoscale spatial resolution. Such a combination could enable spatially resolved biochemical sensing and label-free spectroscopic imaging of complex biological systems, providing new opportunities to investigate their molecular composition, organization, and dynamics.

In conclusion, we have introduced Stimulated Raman Fieldoscopy (SRF), enabling direct electric-field detection of broadband stimulated Raman scattering and infrared-active vibrational responses. By unifying these complementary molecular contrasts within a single field-resolved framework, SRF provides access to the amplitude, phase, and temporal evolution of molecular signals beyond conventional intensity-based observables. Its broad spectral coverage and quantitative concentration sensitivity offer new opportunities for label-free characterization of molecular composition and dynamics in complex chemical and biological systems.


\subsection*{Methods}

\begin{figure}[ht!]
    \centering
    \centerline{\includegraphics{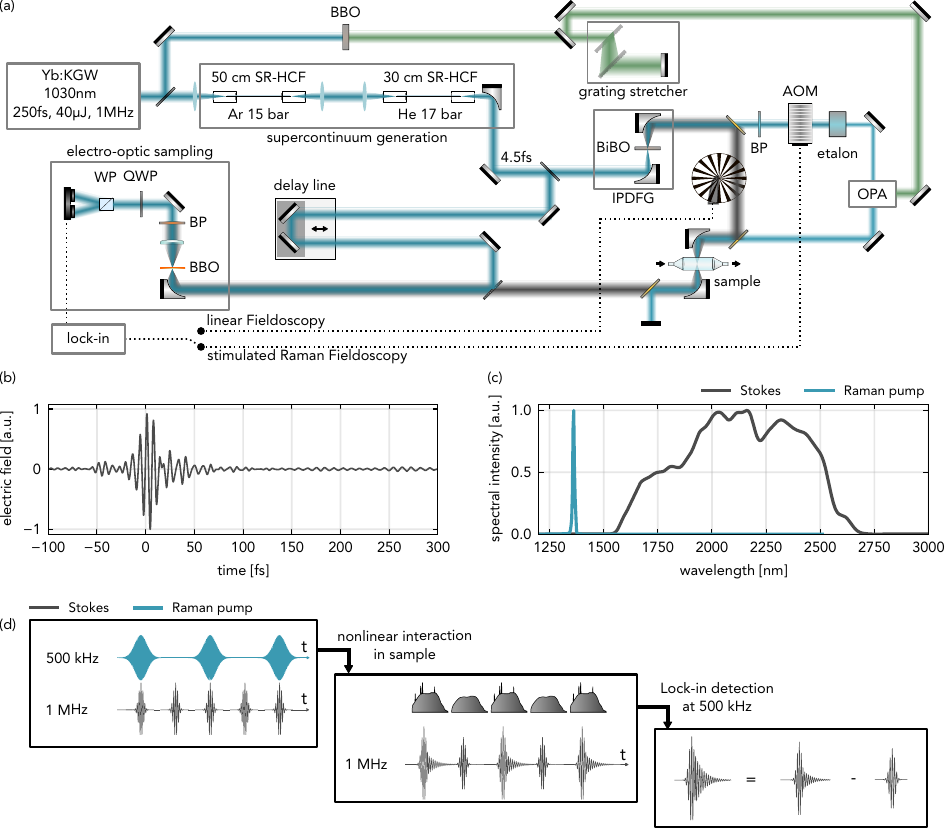}}
    \caption{\textbf{Experimental implementation of Stimulated Raman Fieldoscopy.} (a) Experimental setup for the generation of broadband, CEP-stable Stokes pulses and narrowband Raman pump pulses, combined with electro-optic sampling. (b) Measured temporal electric-field waveform of the Stokes pulse. (c) Spectral intensities of the Stokes and Raman pump pulses. (d) Phase-sensitive lock-in detection scheme for isolating pump-induced electric-field variations. SR-HCF: single-ring hollow-core fiber; IPDFG: intrapulse difference-frequency generation; AOM: acousto-optic modulator; BP: bandpass filter; OPA: optical parametric amplifier; QWP: quarter-wave plate; WP: Wollaston prism.}
    \label{Fig.M1}
\end{figure}

Fig.~\ref{Fig.M1}a illustrates the experimental setup for Stimulated Raman Fieldoscopy. A commercial Yb:KGW laser (CARBIDE, Light Conversion) delivers \SI{250}{fs} pulses at a repetition rate of \SI{1}{MHz} and an average output power of \SI{40}{W}, corresponding to a pulse energy of \SI{40}{\micro J}. The laser output is equally divided between two arms: one pumps an optical parametric amplifier (OPA), while the other undergoes spectral broadening and subsequent temporal compression in two gas-filled hollow-core fiber stages, yielding octave-spanning, \SI{4.5}{fs} pulses centered at \SI{1030}{nm} with a pulse energy of \SI{15}{\micro J}~\cite{srivastava_near-petahertz_2024}. A beam splitter directs 4\% of the compressed pulse energy into the probe arm for electro-optic sampling (EOS). The remaining 96\% is focused into a \SI{500}{\micro m}-thick bismuth borate (BiBO) crystal, where intrapulse difference-frequency generation (IPDFG) produces carrier-envelope-phase-stable (CEP-stable) Stokes pulses with a duration of \SI{13}{fs}, a spectral coverage of 1500--2700~nm, and pulse energies of up to \SI{180}{nJ} (Fig.~\ref{Fig.M1}b,c)~\cite{Fattahi2013, srivastava_180_2024}. To suppress absorption by atmospheric water vapor, the entire Stokes beam path is enclosed and purged with nitrogen to maintain a relative humidity below \SI{5}{\percent}.

To generate the Raman pump pulses, the residual IPDFG driving pulses are spectrally filtered using a bandpass filter (FBH1400-12, Thorlabs) and an etalon with a transmission bandwidth (FWHM) of approximately \SI{145}{GHz}, isolating narrowband pulses centered at \SI{1375}{nm} (Fig.~\ref{Fig.M1}c). The spectrally filtered pulses are amplitude-modulated by an acousto-optic modulator (AOM) and subsequently amplified in a three-stage optical parametric amplifier (OPA) comprising BBO crystals with thicknesses of 5, 4, and \SI{4}{mm} (type I, $\theta = \SI{23.3}{\degree}$). The OPA pump pulses at \SI{515}{nm} are generated by second-harmonic generation (SHG) of the pulses from the second laser arm in a \SI{6}{mm}-thick BBO crystal (type I, $\theta = \SI{23.3}{\degree}$) and temporally stretched to approximately \SI{1.5}{ps} using a pair of transmission gratings (PCG-2660/532-812ds, Ibsen Photonics). The OPA delivers \SI{1.5}{ps} Raman pump pulses with energies of up to \SI{700}{nJ}.

The Raman pump and Stokes beams are collinearly combined with parallel linear polarization and focused onto the sample using an off-axis parabolic mirror with a reflected focal length of \SI{15}{mm}. For measurements of liquid samples, the liquids are continuously circulated through a capillary with a \SI{400}{\micro m} optical path length (CM Scientific, 2540-050) at a flow rate of \SI{25}{\milli\litre\per\minute} using an HPLC pump (Knauer, BlueShadow 80P). The average powers incident on the liquid samples are \SI{230}{mW} for the Raman pump and \SI{48}{mW} for the Stokes beam. Solid samples with a thickness of \SI{500}{\micro m} are investigated using the same focusing geometry. The incident Raman pump and Stokes powers are \SI{210}{mW} and \SI{4}{mW}, respectively, for PMMA, and \SI{65}{mW} and \SI{25}{mW}, respectively, for diamond.

After transmission through the sample, the Raman pump is removed by a dichroic mirror, and the transmitted Stokes pulses are directed to the EOS detection stage. The Stokes and probe pulses are jointly focused into a \SI{5}{\micro m}-thick $\beta$-barium borate (BBO) crystal, where sum-frequency generation (SFG) produces a field polarized orthogonally to the probe field. Within the region of spectral overlap, the coherent superposition of the SFG and probe fields induces a change in the polarization state, which is analyzed using a quarter-wave plate, a Wollaston prism, and a balanced photodetector. The resulting differential signal is linearly sensitive to the instantaneous Stokes electric field. By scanning the relative delay between the Stokes and probe pulses using a mechanical delay line, the temporal electric-field waveform of the transmitted Stokes pulse is reconstructed. The delay is recorded via an interferometric delay-tracking system, which detects both the stage position and residual timing jitter between the Stokes and probe arms~\cite{srivastava_near-petahertz_2024}, providing sub-cycle timing precision (see SI section \ref{timig_stability}).

To resolve the weak electric-field changes induced by nonlinear interactions in the sample, we employ phase-sensitive lock-in detection (Fig.~\ref{Fig.M1}d). The AOM selectively transmits every second Raman pump pulse, reducing the pump repetition rate to \SI{500}{kHz} and thereby modulating the nonlinear contribution to the transmitted Stokes field at the same frequency. Demodulation of the balanced photodetector signal at \SI{500}{kHz} isolates the pump-induced electric-field variations while strongly suppressing pump-independent background contributions. For linear Fieldoscopy measurements, the Raman pump is blocked, and the Stokes beam is amplitude-modulated at \SI{10}{kHz} using a mechanical chopper. Demodulation at this frequency retrieves the transmitted Stokes electric-field waveform in the absence of the Raman pump. 

\section*{Declarations}
The authors declare no competing interests. The data supporting this study’s findings are available from the corresponding author upon reasonable request.

\section*{Acknowledgment}
This work was supported by research funding from the Max Planck Society and funding from the ERC Consolidator Grant ID: 101125670. S.J. and K.S. acknowledge the Erlangen Graduate School scholarship in Advanced Optical Technologies by the Bavarian State Ministry for Science and Art. K.S. is part of the Max Planck School of Photonics, supported by the German Federal Ministry of Education and Research (BMBF), the Max Planck Society, and the Fraunhofer Society. The authors thank A. Yazici for his assistance with 3D printing and S. Maniappan for valuable discussions. AI-assisted tools were used to refine the language and improve the clarity of the manuscript.

\section*{Authors' contributions} HF and KS designed the experiment. KS developed the experimental setup and performed the measurements. SJ contributed to the measurements. SJ, KS, and HF performed the data analysis. AS, AH developed the linear Fieldoscopy setup. KS and HF wrote the manuscript. All authors reviewed the manuscript. 
\newpage
\printbibliography
\clearpage
\begin{refsection}   
\begin{center}
  {\LARGE\bfseries Supplementary Information}\\[1ex]
  {\large Stimulated Raman Fieldoscopy}
\end{center}

\setcounter{section}{0}
\setcounter{figure}{0}
\setcounter{table}{0}
\setcounter{equation}{0}
\renewcommand{\thesection}{S\arabic{section}}
\renewcommand{\thefigure}{S\arabic{figure}}
\renewcommand{\thetable}{S\arabic{table}}
\renewcommand{\theequation}{S\arabic{equation}}

\section{Assignment of Spectral Features in Acetonitrile Measurements}\label{bands}

To isolate the molecular response from the instantaneous nonresonant background, the measured time-domain electric field was temporally gated from \SI{100}{\femto\second} to \SI{2000}{\femto\second} (Fig. \ref{Fig.2} of the main text). The resulting complex spectrum exhibits a rich array of features that can be broadly classified into three categories: Raman-active vibrational resonances, infrared absorption bands, and systematic experimental signatures.

\textbf{Stimulated Raman Resonances.} 
The pump-induced differential field spectrum exhibits several distinct peaks that are not resolved in the linear field measurement. These correspond to the Raman-active vibrational modes of acetonitrile: the C--C stretch ($\nu_{\mathrm{CC}}$) at \SI{919}{\wavenumber}, the symmetric CH$_3$ bend ($\delta_s(\mathrm{CH}_3)$) at \SI{1374}{\wavenumber}, the C$\equiv$N stretch ($\nu_{\mathrm{CN}}$) at \SI{2252}{\wavenumber}, the symmetric CH$_3$ bending overtone ($2\delta_s(\mathrm{CH}_3)$) at \SI{2732}{\wavenumber}, the symmetric CH$_3$ stretch ($\nu_s(\mathrm{CH}_3)$) at \SI{2942}{\wavenumber} \cite{Bec2019_NitrileOvertones}.

\textbf{Infrared Combination and Overtone Bands.} 
In addition to the Raman features, both the linear and nonlinear spectra capture near-infrared overtone and combination bands of acetonitrile. These include the $\mathrm{CH}_3+\mathrm{CH}_3$ combination bands located at \SI{4030}{\wavenumber}, 4300--\SI{4500}{\wavenumber}, and 5600--\SI{6000}{\wavenumber}, as well as the $\mathrm{CH}_3+\mathrm{CN}$ combination band spanning 5100--\SI{5400}{\wavenumber} \cite{Bec2019_NitrileOvertones}.

\textbf{Environmental and System Signatures.} 
Finally, the spectra contain non-sample features arising from the experimental environment and the optical setup. The features near \SI{3800}{\wavenumber} and \SI{5300}{\wavenumber} are attributed to vibrational absorption bands of residual atmospheric water vapor in the nitrogen-purged enclosure, which retains a relative humidity of approximately \SI{5}{\percent}~\cite{srivastava_near-petahertz_2024}. Furthermore, a pronounced peak at \SI{6500}{\wavenumber} is a systematic artifact arising from the sharp spectral cutoff of the dichroic mirror in the Stokes beam path, a hard edge that manifests mathematically as long-lasting ringing in the time domain.

\section {Theoretical treatment of stimulated Raman Fieldoscopy}\label{theory_SRF}

Throughout this derivation, $\omega$ denotes the optical angular frequency within the Stokes spectrum, $\omega_\mathrm{p}$ the Raman pump angular frequency, $I_\mathrm{p}$ the pump intensity, $I_\mathrm{S}$ the Stokes intensity, $L$ the interaction length (the sample thickness in the uniform-medium approximation), and $c$ the speed of light in vacuum. We use the propagation factor $a(\omega)=\omega L/(2c)$ and adopt the Fourier convention
\begin{equation}
    \tilde{E}(\omega)=\int_{-\infty}^{\infty}
    E(t)e^{-i\omega t}\,\mathrm{d}t,
\end{equation}
such that a positive propagation delay $\tau$ introduces the spectral phase factor $e^{-i\omega\tau}$. The incident and linearly transmitted Stokes spectra are denoted by $\tilde{E}_\mathrm{S}(\omega)$ and $\tilde{E}_\mathrm{tr}(\omega)$, respectively. Common nonresonant linear propagation and transmission factors are factored out, unless stated otherwise. The quantities $\chi_\mathrm{XPM}$, $\chi_\mathrm{FWM}$, and $\chi_\mathrm{R}(\omega)$ denote intensity-normalized effective nonlinear coefficients, expressed in $\mathrm{m^2/W}$, that incorporate the relevant tensor and numerical prefactors, the field-to-intensity conversion, and the background refractive-index dependence. They are distinguished from the conventional third-order susceptibility $\chi^{(3)}$, which has SI units of $\mathrm{m^2/V^2}$. The effective linear infrared susceptibility $\chi_\mathrm{IR}(\omega)$ and the retrieved field ratio $\chi_\mathrm{eff}(\omega)$, introduced below, are dimensionless.
\subsection{Mechanisms of imprinting the linear infrared response onto the pump-modulated Stokes field}

The pump-induced modulation responsible for mapping the linear Stokes field onto the detected signal must originate from a third-order nonlinear optical process, as the investigated isotropic samples exhibit a vanishing second-order susceptibility, $\chi^{(2)}$. Furthermore, the underlying mechanism must preserve the phase coherence of the Stokes field while remaining insensitive to the carrier--envelope phase (CEP) of the Raman pump, since only phase-stable field contributions survive electro-optic sampling and subsequent lock-in detection. Two nonlinear mechanisms are consistent with these requirements: cross-phase modulation (XPM) and non-degenerate four-wave mixing (FWM) involving an unseeded idler. 

In the case of XPM, the pump-induced refractive index change, $\Delta n_\text{XPM}=\chi_\text{XPM}I_\text{p}/2$, depends solely on the pump intensity and is therefore inherently insensitive to the pump CEP. The resulting pump-induced modification of the linear Stokes field is given by
\begin{equation}
    \Delta\tilde{E}_\text{tr-XPM}(\omega)
    =-i\,a(\omega)\,\chi_\text{XPM}\,I_\text{p}\,
    \tilde{E}_\text{tr}(\omega).
\end{equation} 
The resulting field modulation scales linearly with the pump intensity $I_\text{p}$ and the transmitted Stokes field $\tilde{E}_\text{tr}$ (and thus with $\sqrt{I_\text{S}}$). Moreover, for a real-valued XPM susceptibility, the induced field is in phase quadrature with the transmitted field, as reflected by the factor $-i$. Since XPM acts on the entire transmitted field, it also maps the free-induction decays associated with linear infrared resonances onto the detected signal.

In non-degenerate FWM, the interaction of two pump fields with the complex conjugate of the Stokes field generates an idler at $\omega_\mathrm{i}=2\omega_\mathrm{p}-\omega$ through the nonlinear polarization $P_\mathrm{i}^{(3)}\propto\chi_\mathrm{FWM}^{(3)}E_\mathrm{p}^2E_\mathrm{S}^*$, where $E_\mathrm{p}$ and $E_\mathrm{S}$ denote complex field amplitudes and $\chi_\mathrm{FWM}^{(3)}$ is the conventional susceptibility for idler generation. Although the idler carries a phase contribution of $2\phi_\mathrm{p}$, the pump phase cancels upon coupling back into the Stokes mode through $E_\mathrm{p}^2E_\mathrm{i}^*$. Hence, the cascaded modification of the Stokes field is insensitive to the pump CEP.

In the absence of an idler seed, the FWM-induced change in the Stokes mode requires two successive nonlinear interactions. Let $g_\mathrm{S}$ and $g_\mathrm{i}$ be the Stokes and idler coupling coefficients per unit length, respectively, each proportional to $I_\mathrm{p}$. For a uniform, lossless medium, the coupled-wave equations give to lowest nonvanishing order
\begin{equation}
    \Delta\tilde{E}_\mathrm{tr-FWM}(\omega)
    \approx \xi(\Delta kL)\,g_\mathrm{S}g_\mathrm{i}^*L^2
    \tilde{E}_\mathrm{tr}(\omega),
\end{equation}
where $\Delta k=2k_\mathrm{p}-k_\mathrm{S}-k_\mathrm{i}$ is the collinear phase mismatch (with $k_j=n(\omega_j)\omega_j/c$). 

In the low-gain regime ($|g_\mathrm{S}g_\mathrm{i}^*|^{1/2}L\ll1$), and representing the product of the Stokes and idler couplings by a single effective coupling strength, the FWM contribution may be written as
\begin{equation}
    \Delta\tilde{E}_\mathrm{tr-FWM}(\omega)
    \approx\xi(\Delta kL)
    \big[a(\omega)\chi_\mathrm{FWM}I_\mathrm{p}\big]^2
    \tilde{E}_\mathrm{tr}(\omega).
\end{equation}
where $\xi$ is a generally complex factor that accounts for the phase mismatch and is of order unity near phase matching. This expression describes only the cascaded contribution to the Stokes mode, not the directly generated idler field. The FWM-induced field modulation thus differs from XPM in its quadratic dependence on the pump intensity $I_\text{p}$, while exhibiting the same linear dependence on the transmitted Stokes field. 


The two mechanisms can therefore be distinguished by their dependence on the pump intensity, but not on the Stokes intensity, as both scale linearly with the transmitted Stokes field $\tilde{E}_\text{tr}$ and hence with $\sqrt{I_\text{S}}$ in the low-gain regime. XPM modifies the Stokes field in a single nonlinear interaction. In contrast, the unseeded FWM contribution requires two successive interactions: the idler must first be generated from the Stokes field before it can couple back into the Stokes mode. Since each interaction is weak, this two-step process is strongly suppressed relative to XPM, even under perfect phase matching. Any phase mismatch reduces the FWM contribution further.
For the \SI{400}{\micro\metre}-thick acetonitrile sample, the observed linear dependence of the pump-induced infrared feature at \SI{5950}{\per\centi\metre} on pump power in the low-power regime supports XPM as the dominant mechanism, assuming a fixed pump pulse profile and spatial mode. This behavior is inconsistent with a predominantly quadratic contribution from cascaded FWM involving an unseeded idler. Furthermore, the experimentally observed quadrature relation is consistent with a real-valued pump-induced refractive-index modulation, although it does not uniquely establish its microscopic origin.

\begin{center}
\begin{tabular}{lcc}
 & XPM & FWM (unseeded idler) \\ \hline
Pump dependence of $\Delta E_\text{tr}$ & $\propto I_\text{p}$ & $\propto I_\text{p}^2$ \\
Stokes dependence of $\Delta E_\text{tr}$ & $\propto\sqrt{I_\text{S}}$ & $\propto\sqrt{I_\text{S}}$ \\
Phase relative to $\tilde{E}_\text{tr}$ & $-\pi/2$ & depends on phase mismatch \\
\end{tabular}
\end{center}

\subsection{Stimulated Raman Fieldoscopy vs. conventional SRS detection}
Conventional stimulated Raman scattering (SRS) measurements detect a change in the Stokes intensity resulting from interference between the strong Stokes field $E_\mathrm{S}$ and the weak Raman-induced field $E_\mathrm{SRS}$. For complex field amplitudes in a medium of refractive index $n$, the intensity is $I=n\varepsilon_0c|E|^2/2$, where $\varepsilon_0$ is the vacuum permittivity. Considering the Raman-induced intensity change,
\begin{equation}
\Delta I \propto |E_{\mathrm{tr}} + E_{\mathrm{SRS}}|^2 - |E_{\mathrm{tr}}|^2 =\left(I_{\mathrm{tr}} + I_{\mathrm{SRS}} + E_{\mathrm{SRS}}E_{\mathrm{tr}}^{*} + E_{\mathrm{SRS}}^{*}E_{\mathrm{tr}}\right)-I_{\mathrm{tr}}. 
\end{equation}
Since the Raman-induced field is much weaker than the Stokes field ($E_{\mathrm{SRS}} \ll E_{\mathrm{S}}$), the quadratic term $|E_{\mathrm{SRS}}|^2=I_\mathrm{SRS}$ can be neglected, leaving only the interference term
\begin{equation}
\Delta I \propto E_{\mathrm{SRS}}E_{\mathrm{tr}}^{*} + E_{\mathrm{SRS}}^{*}E_{\mathrm{tr}}
\propto 2\,\mathrm{Im}\{\chi^{(3)}\} I_{\mathrm{tr}} I_{\mathrm{p}}L,
\end{equation}
which corresponds to the signal measured in conventional SRS experiments \cite{Cheng2013}. At resonance, the nonlinear susceptibility is linearly proportional to the number of Raman scatterers in the volume $\chi^{(3)} \propto N$ while $\mathrm{Re}\{\chi^{(3)}\}=0$. Hence, the SRS signal is linearly proportional to the sample's concentration as well as to its thickness $L$.

In contrast, stimulated Raman Fieldoscopy directly detects the electric field of the nonlinear response. By detecting the electric field of the transmitted Stokes pulse, the measured signal corresponds to the induced Raman field itself,
\begin{equation}
\Delta E =  (E_{\mathrm{tr}} + E_{\mathrm{SRS}}) - E_{\mathrm{tr}}= E_{\mathrm{SRS}} \propto \chi_\mathrm{R} I_{\mathrm{p}} \sqrt{I_{\mathrm{S}}}L.
\end{equation}
where the real propagation and intensity-conversion factors are implicit and the field phase is expressed relative to that of the driving Stokes field \cite{Cheng2013}. This field‑resolved detection captures both the amplitude and phase of the stimulated Raman field, enabling direct access to the complex third‑order nonlinear susceptibility $\chi^{(3)}$. Hence, the detected field strength is linearly proportional to the sample's concentration as well as its thickness. In the weak-interaction regime, the detected field amplitude scales linearly with the molecular concentration, the Raman pump intensity, and the sample thickness. Unlike conventional intensity-based SRS detection, Stimulated Raman Fieldoscopy exhibits a square-root dependence on the Stokes intensity ($\sqrt{I_{\mathrm{S}}}$), thereby reducing the sensitivity of the detected Raman signal to relative intensity fluctuations of the Stokes beam.

\subsection{Origin of the quadrature factor and the relation between $\chi_\text{eff}$ and $\chi_\text{R}$}

We first consider a medium with a real, weakly dispersive background refractive index $n(\omega)$ and no linear absorption resonances within the Stokes bandwidth. Hence, the common linear transfer function is removed from the propagation equations, so that the incident Stokes spectrum $\tilde{E}_\mathrm{S}(\omega)$ also represents the unperturbed driving spectrum in this reference frame. We neglect pump depletion, substantial changes in the driving Stokes field, diffraction, and temporal walk-off within the sample. We evaluate the direct XPM and Raman-induced contributions to first order in the nonlinear interaction.

\paragraph{Cross-phase modulation (main pulse).}
The intense picosecond Raman pump modifies the refractive index experienced by the femtosecond Stokes pulse through the optical Kerr effect. For an approximately instantaneous, nonresonant scalar Kerr response and co-polarized fields,
\begin{equation}
    \Delta n_\mathrm{XPM}
    =\frac{\chi_\mathrm{XPM}I_\mathrm{p}}{2}
    =2n_2I_\mathrm{p},
\end{equation}
where $n_2$ is the nonlinear refractive-index coefficient in the scalar approximation. Assuming a real, weakly dispersive $\Delta n_\mathrm{XPM}$ and an approximately constant pump intensity during the Stokes pulse, the pump-on field acquires an additional nonlinear phase,
\begin{equation}
    \tilde{E}_\mathrm{on}(\omega)
    =\tilde{E}_\mathrm{S}(\omega)
      e^{-i\omega\Delta n_\mathrm{XPM}L/c}
    \approx\tilde{E}_\mathrm{S}(\omega)
      \left[1-i\frac{\omega L}{c}\Delta n_\mathrm{XPM}\right],
\end{equation}
where the exponential is expanded to first order in the nonlinear phase shift. The differential field isolated by lock-in detection is consequently given by
\begin{equation}
\begin{aligned}
    \Delta\tilde{E}\mathrm(\omega) = E_\mathrm{on}-E_\mathrm{S}
    &=-i\frac{\omega L}{c}\Delta n_\mathrm{XPM}
      \tilde{E}_\mathrm{S}(\omega)\\
    &=-ia(\omega)\chi_\mathrm{XPM}I_\mathrm{p}
      \tilde{E}_\mathrm{S}(\omega).
\end{aligned}
    \label{eq:dE_main}
\end{equation}
A real refractive-index change produces pure phase modulation. The factor $-i$ therefore places the differential field in quadrature with the driving Stokes field to first order. In the absence of long-lived molecular response of the medium in the linear Stokes field, the instantaneous XPM contribution is predominantly confined to the main pulse.

\paragraph{Stimulated Raman response (molecular response).}
The nonlinear interaction between pump and Stokes fields drives a resonant third-order polarization at the Stokes frequency. With the intensity-normalized effective Raman susceptibility defined to include the factor $1/n(\omega)$, this polarization is written as
\begin{equation}
    \tilde{P}^{(3)}(\omega)
    =\varepsilon_0n(\omega)\chi_\mathrm{R}(\omega)
    I_\mathrm{p}\tilde{E}_\mathrm{S}(\omega).
    \label{eq:P3}
\end{equation}
Equivalently, if $\bar{\chi}_\mathrm{R}(\omega)$ denotes the intensity-normalized susceptibility before including the background refractive-index factor, then $\chi_\mathrm{R}(\omega)=\bar{\chi}_\mathrm{R}(\omega)/n(\omega)$. Assuming that the Raman pump is sufficiently narrowband, the effective Raman susceptibility can be represented by a sum of complex Lorentzians,
\begin{equation}
    \chi_\text{R}(\omega)
    =\sum_k\frac{A_k}
    {\Omega_k-(\omega_\text{p}-\omega)-i\Gamma_k}.
\end{equation}
Here, $A_k$, $\Omega_k$, and $\Gamma_k$ denote the real resonance strength, vibrational angular frequency, and dephasing rate of the $k$-th Raman mode, respectively. The resonance strength scales linearly with the molecular number density, $A_k\propto N$ and the dephasing time is $1/\Gamma_k$. Slowly varying conversion factors are incorporated in $A_k$.

Within the slowly varying envelope approximation, the nonlinear polarization radiates a secondary electric field into the Stokes mode according to
\begin{equation}
    \frac{\partial\tilde{E}}{\partial z}
    =-i\,\frac{\omega}{2n(\omega)c\,\varepsilon_0}\,
    \tilde{P}^{(3)}(\omega).
    \label{eq:SVEA}
\end{equation}
In the weak-interaction and undepleted-pump regime, integration over the sample thickness $L$ yields the Raman-induced field contribution
\begin{equation}
    \Delta\tilde{E}_\mathrm{R}(\omega)
    \approx-ia(\omega)\chi_\mathrm{R}(\omega)
    I_\mathrm{p}\tilde{E}_\mathrm{S}(\omega).
    \label{eq:dE_R}
\end{equation}
The factor $-i$ reflects the intrinsic phase quadrature between the driving nonlinear polarization and its radiated electric field. At the $k$-th Raman resonance, where $\omega_\text{p}-\omega=\Omega_k$, the corresponding resonant contribution to the Raman susceptibility is purely imaginary,
\begin{equation}
    \chi_{\text{R},k}(\omega_\text{p}-\Omega_k)
    =\frac{iA_k}{\Gamma_k}.
\end{equation}
Hence, the corresponding Raman-induced electric field is in phase with the driving Stokes field for $A_k>0$ (gain), and in antiphase for $A_k<0$ (loss). Contributions from neighboring resonances or a nonresonant background may modify the phase of the total response at a given resonance frequency.

The distinct temporal characteristics of the instantaneous XPM and resonant Raman responses enable their approximate separation through temporal gating. In the present experiment, the \SI{13}{\femto\second} Stokes pulse is overlapped with a \SI{1.5}{\pico\second} Raman pump centered at \SI{1375}{\nano\metre}. The XPM contribution is predominantly confined to the main-pulse window ($|t|<t_0$), whereas the coherent Raman response persists in the delayed molecular window ($t_1<t<t_2$), with $t_1=\SI{100}{\femto\second}$ and $t_2=\SI{2000}{\femto\second}$ for the analysis discussed here.

If each window predominantly isolates its intended contribution and the resulting spectral distortions are small,
\begin{equation}
\begin{aligned}
    \tilde{E}_\mathrm{main}(\omega)
    &\approx-ia(\omega)I_\mathrm{p}\chi_\mathrm{XPM}
      \tilde{E}_\mathrm{S}(\omega),\\
    \tilde{E}_\mathrm{mol}(\omega)
    &\approx-ia(\omega)I_\mathrm{p}\chi_\mathrm{R}(\omega)
      \tilde{E}_\mathrm{S}(\omega).
\end{aligned}
\end{equation}
The instantaneous XPM contribution can thus serve as an intrinsic amplitude and phase reference for the delayed Raman response. These expressions describe the idealized case in which the Raman pump remains effectively constant over the relevant molecular emission; the finite pump envelope and temporal gating can modify the measured line shapes and resonance amplitudes.

\paragraph{Effective susceptibility.}
By normalizing the complex spectrum of the temporally isolated molecular response to that of the main pulse, the common factors $-i$, $a(\omega)$, $I_\mathrm{p}$, and $\tilde{E}_\mathrm{S}(\omega)$ cancel within the preceding approximation. The resulting dimensionless effective molecular transfer function, referred to here as the effective susceptibility, is
\begin{equation}
    \chi_\text{eff}(\omega)
    =\frac{\tilde{E}_\text{mol}(\omega)}
    {\tilde{E}_\text{main}(\omega)}
    \approx\frac{\chi_\text{R}(\omega)}{\chi_\text{XPM}}
    =K\,\chi_\text{R}(\omega),
    \qquad K=\frac{1}{\chi_\text{XPM}}.
    \label{eq:chi_eff_approx}
\end{equation}
Assuming a real-valued, spectrally flat Kerr response, $K$ is a real, frequency-independent scaling factor determined by the effective Kerr response of the sample and capillary windows. The retrieved effective susceptibility therefore preserves the characteristic absorptive and dispersive line shapes, resonance frequencies, linewidths, and relative spectral phases of the Raman susceptibility. Furthermore, this normalization eliminates the explicit dependence on the excitation intensities and the spectral amplitude and phase of the incident Stokes field, thereby providing an intrinsic reference for the robust retrieval of the complex molecular response.

At the $k$-th Raman resonance, where $\omega_\text{p}-\omega=\Omega_k$, the corresponding contribution to the effective susceptibility approaches
\begin{equation}
    \chi_{\text{eff},k}(\omega_\text{p}-\Omega_k)
    =\frac{iKA_k}{\Gamma_k}.
\end{equation}
For $KA_k>0$, this relation accounts for the characteristic relative phase of $\pi/2$ between the Raman response and the pump-modulated main pulse observed in Fig.~\ref{Fig.2}c. This phase difference reflects the intrinsic quadrature relation between the real-valued Kerr reference and the imaginary resonant Raman susceptibility. Consequently, $\operatorname{Im}\chi_\text{eff}$ captures the absorptive line shape, whereas $\operatorname{Re}\chi_\text{eff}$ reproduces the corresponding dispersive profile. The signs of these contributions are governed by the sign of $\chi_\text{XPM}$ and the adopted Fourier convention.

Provided that the main-pulse window is dominated by the instantaneous XPM contribution and the delayed temporal window isolates the Raman-induced field without significant spectral distortion, the retrieved effective susceptibility preserves the resonance frequencies, linewidths, and relative amplitudes of the underlying Raman susceptibility. Furthermore, since $A_k\propto N$, the resonance amplitudes scale linearly with molecular concentration, provided that the Kerr-induced normalization factor $K$ remains approximately constant across the investigated concentration range.

\paragraph{Combined linear (infrared) and Raman contributions to $\chi_\text{eff}$.}
We now include linear infrared absorption resonances within the Stokes bandwidth. In addition to driving the nonlinear interactions discussed above, the incident Stokes field directly excites infrared-active molecular transitions through the linear response of the medium. With the nonresonant background propagation factored out, the transmitted field is
\begin{equation}
    \tilde{E}_\text{tr}(\omega)
    =\tilde{E}_\text{S}(\omega)
    e^{-i\omega n_\text{lin}(\omega)L/c},
\end{equation}
where $n_\mathrm{lin}(\omega)$ denotes the complex resonant contribution to the refractive index. For a weak resonant contribution $\chi_\mathrm{IR}^{(1)}(\omega)$ to the ordinary linear susceptibility of a medium with background index $n(\omega)$, expansion of the refractive index gives
\begin{equation}
    n_\mathrm{lin}(\omega)
    \approx\frac{\chi_\mathrm{IR}^{(1)}(\omega)}{2n(\omega)}
    \equiv\frac{\chi_\mathrm{IR}(\omega)}{2},
    \qquad
    \chi_\mathrm{IR}=\chi_\mathrm{IR}'+i\chi_\mathrm{IR}''.
\end{equation}
The effective infrared susceptibility is thus defined to incorporate the background refractive-index factor. When $a(\omega)|\chi_\mathrm{IR}(\omega)|\ll1$, the transmitted field can be approximated as
\begin{equation}
    \tilde{E}_\mathrm{tr}(\omega)
    \approx\tilde{E}_\mathrm{S}(\omega)
       \left[1-ia(\omega)\chi_\mathrm{IR}(\omega)\right].
\end{equation}
The second term represents the coherent electric field radiated by the infrared-active molecular transitions, which persists beyond the excitation pulse as a free-induction decay (FID). Although accessible through linear Fieldoscopy, this pump-independent contribution cancels in stimulated Raman fieldoscopy because lock-in detection isolates the difference between the pump-on and pump-off fields.

However, the pump-induced refractive index change introduces an additional optical propagation delay, 
\begin{equation}
    \tau_\mathrm{XPM}
    =\frac{L\Delta n_\mathrm{XPM}}{c}
    =\frac{\chi_\mathrm{XPM}I_\mathrm{p}L}{2c}.
\end{equation}
For a weakly dispersive Kerr response and an approximately constant pump intensity across the relevant emission window, the linear and XPM propagation factors commute and the XPM-induced phase modulation acts on the entire transmitted field, including the infrared FID. Retaining first order in the nonlinear phase shift and the leading resonant infrared correction gives
\begin{equation}
\begin{aligned}
    \Delta\tilde{E}_\mathrm{tr-XPM}(\omega)
    &\approx-i\omega\tau_\mathrm{XPM}
         \tilde{E}_\mathrm{tr}(\omega)\\
    &\approx-ia(\omega)I_\mathrm{p}\chi_\mathrm{XPM}
         \tilde{E}_\mathrm{S}(\omega)
       \left[1-ia(\omega)\chi_\mathrm{IR}(\omega)\right].
\end{aligned}
\end{equation}
The first term is the instantaneous XPM modulation of the main Stokes pulse, whereas the second is the leading XPM-mediated infrared response, proportional to $I_\mathrm{p}\chi_\mathrm{XPM}\chi_\mathrm{IR}$. This mixed term is retained despite being second order in the two distinct propagation perturbations, since it is the lowest-order contribution that maps the linear infrared response into the pump-dependent signal.

Adding the direct resonant stimulated Raman contribution and retaining the delayed portions of the respective fields yields, under the same temporal-gating approximation,
\begin{equation}
    \tilde{E}_\mathrm{mol}(\omega)
    \approx-ia(\omega)I_\mathrm{p}\tilde{E}_\mathrm{S}(\omega)
    \left[\chi_\mathrm{R}(\omega)
       -ia(\omega)\chi_\mathrm{XPM}\chi_\mathrm{IR}(\omega)
    \right].
\end{equation}

In forming this expression, we assume that mixed Raman--infrared propagation terms (including Raman scattering of the infrared FID and linear filtering of the Raman-induced field) are negligible, as is expected when the relevant resonances are weak and spectrally separated. They are not excluded solely by the order in pump intensity. We also neglect the cascaded FWM contribution and higher-order Kerr phase terms.

The additional phase factor of $-i$ associated with the XPM-mediated infrared contribution provides a physical basis for the complementary quadratures of the two molecular responses. Normalizing the complex molecular spectrum to the main-pulse spectrum yields
\begin{equation}
\begin{aligned}
    \chi_\mathrm{eff}(\omega)
    &=\frac{\tilde{E}_\mathrm{mol}(\omega)}
           {\tilde{E}_\mathrm{main}(\omega)}\\
    &\approx K\chi_\mathrm{R}(\omega)
       -ia(\omega)\chi_\mathrm{IR}(\omega),
    \qquad K=\frac{1}{\chi_\mathrm{XPM}}.
\end{aligned}
    \label{eq:chi_eff_full}
\end{equation}

The retrieved effective susceptibility thus comprises two distinct contributions: the resonant Raman susceptibility scaled by the Kerr-induced normalization factor $K$, and the linear infrared susceptibility. The real and imaginary parts of the infrared contribution are obtained from
\begin{equation}
    -ia(\omega)(\chi_\mathrm{IR}'+i\chi_\mathrm{IR}'')
    =a(\omega)\chi_\mathrm{IR}''
      -ia(\omega)\chi_\mathrm{IR}'.
\end{equation}

Consequently, for real $K$, the absorptive and dispersive components of the infrared susceptibility appear in opposite quadratures of $\chi_\text{eff}$ relative to those of the Raman susceptibility, as summarized below:
\begin{center}
\begin{tabular}{lll}
\hline
Contribution & $\operatorname{Re}\chi_\text{eff}$ & $\operatorname{Im}\chi_\text{eff}$ \\
\hline
Stimulated Raman 
& Dispersive: $K\,\operatorname{Re}\chi_\text{R}$ 
& Absorptive: $K\,\operatorname{Im}\chi_\text{R}$ \\
Linear infrared 
& Absorptive: $\frac{\omega L}{2c}\,\chi_\text{IR}''$ 
& Dispersive: $-\frac{\omega L}{2c}\,\chi_\text{IR}'$ \\
\hline
\end{tabular}
\end{center}
This interchange of the absorptive and dispersive quadratures provides an intrinsic phase-based spectroscopic contrast for distinguishing Raman and infrared resonances within a single field-resolved measurement, without requiring separate acquisition of their respective spectra.

At the center of an isolated infrared absorption resonance, the infrared susceptibility is predominantly imaginary, with $\chi_\text{IR}''<0$ under the adopted Fourier convention. The corresponding contribution to $\chi_\text{eff}$ is therefore real and negative, exhibiting a spectral phase of $\pi$. In contrast, the resonant Raman contribution is purely imaginary and exhibits a spectral phase of $\pi/2$ for positive $KA_k$, consistent with the experimentally observed phase distinction in Fig.~\ref{Fig.2}c.

The base-10 resonant absorbance is defined as $A(\omega)=-\log_{10}T(\omega)$, where $T(\omega)$ is the linear intensity transmission relative to the nonresonant background. Within the exponential propagation model, $T(\omega)=\exp[2a(\omega)\chi_\mathrm{IR}''(\omega)]$ and hence
\begin{equation}
    a(\omega)|\chi_\mathrm{IR}''(\omega)|
    =\frac{\ln 10}{2}A(\omega).
\end{equation}
The infrared contribution to the retrieved effective susceptibility therefore satisfies
\begin{equation}
    \operatorname{Re}\chi_\mathrm{eff}^\mathrm{IR}(\omega)
    \approx-\frac{\ln 10}{2}A(\omega).
\end{equation}
Thus, within the simplified model, the infrared contribution to the real part of $\chi_\mathrm{eff}$ reproduces the linear infrared absorbance spectrum up to a known multiplicative factor. Unlike the Raman contribution, whose magnitude is governed by the Kerr-induced normalization factor $K$, the normalized infrared contribution is independent of both $\chi_\text{XPM}$ and $I_\text{p}$, as these quantities cancel upon normalization to the main pulse. This relationship is valid in the limit of weak resonant perturbations, $\omega L|\chi_\text{IR}(\omega)|/2c\ll1$, consistent with the perturbative approximation adopted throughout the derivation. Higher-order interactions, including stimulated Raman scattering of the infrared free-induction decay, are neglected.

\section{Concentration-dependent field evolution and timing stability}\label{timig_stability}
\begin{figure}[!ht]
    \centering
    \centerline{\includegraphics[]{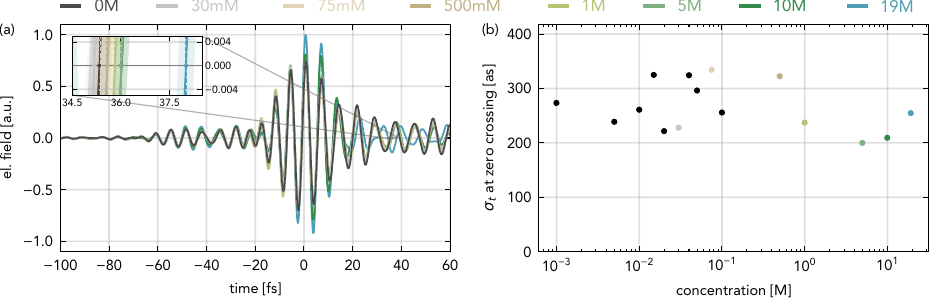}}
    \caption{\textbf{Concentration-dependent main-pulse waveforms and timing precision.}
(a) Electric-field waveforms measured by stimulated Raman fieldoscopy in
acetonitrile--isopropanol mixtures (\SI{0}{M} to \SI{19}{M}), recorded on a single
measurement day. Inset: magnified view of the zero crossing at
$t\approx\SI{36}{fs}$. Shaded areas indicate $\pm1\sigma$ of the electric field over
the individual scans of each measurement.
(b) Standard deviation $\sigma_t$ of the zero-crossing time shown in the inset,
evaluated over the individual scans, for all acetonitrile concentrations measured
on the same day. Coloured markers correspond to the concentrations shown in (a). Black markers show additional concentrations not shown in (a).}
    \label{Fig_SI_timing_stability}
\end{figure}

To assess the temporal stability of the field-resolved measurements, we evaluate the main pulse of the pump-modulated Stokes waveform for several acetonitrile concentrations measured on a single day (Fig.~\ref{Fig_SI_timing_stability}a). The waveforms overlap closely within the main pulse. After the main pulse, the waveforms begin to deviate, with the deviation from the \SI{0}{M} reference increasing with acetonitrile concentration (inset of Fig.~\ref{Fig_SI_timing_stability}a). As a measure of the timing precision, we determine the zero-crossing time near $t\approx\SI{36}{fs}$ for each individual scan and calculate its standard deviation $\sigma_t$ (Fig.~\ref{Fig_SI_timing_stability}b). The resulting timing fluctuations remain below \SI{350}{as} for all investigated concentrations.

\section{Time--frequency analysis of the molecular response}\label{spectrogram}
\begin{figure}[!ht]
    \centering
    \centerline{\includegraphics[]{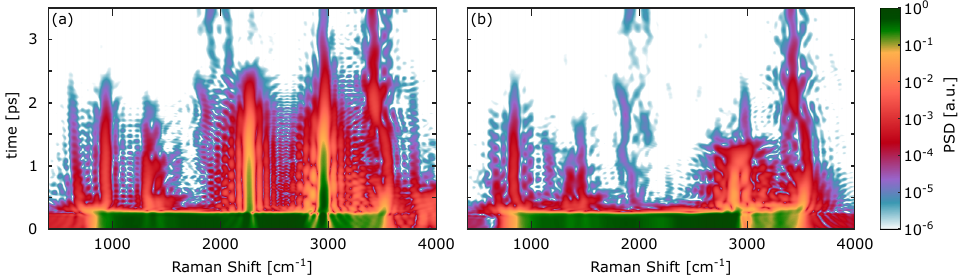}}
    \caption{\textbf{Time--frequency analysis of the molecular response.}
(a) Spectrogram of the pump-induced electric field measured in pure acetonitrile.
(b) Corresponding spectrogram for pure isopropanol.}
    \label{Fig_SI_spectrogram}
\end{figure}

To visualize the temporal evolution of the individual vibrational resonances, we compute spectrograms of the pump-induced electric field using a short-time Fourier transform with a sliding temporal window (Fig.~\ref{Fig_SI_spectrogram}). Each resonance appears as a vertical band whose decay along the time axis reflects its dephasing time. Pure acetonitrile (Fig.~\ref{Fig_SI_spectrogram}a) and pure isopropanol (Fig.~\ref{Fig_SI_spectrogram}b) exhibit distinct sets of long- and short-lived resonances, illustrating how time-resolved field detection provides access to both the spectral position and the temporal dynamics of each vibrational mode.

\printbibliography[title={Supplementary References}]
\end{refsection}
\end{document}